\PassOptionsToPackage{cmex10}{amsmath}
\documentclass[pdflatex,sn-vancouver-num]{sn-jnl}
\usepackage{graphicx,amsmath,booktabs,tabularx,array,placeins,pdfpages,xr,lineno,xcolor}

\setcitestyle{numbers,square,comma}

\renewcommand{\abstractheadfont}{\normalfont\fontsize{11}{14}\bfseries\selectfont\titraggedcenter}
\renewcommand{\abstractfont}{\normalfont\linespread{1.15}\fontsize{11}{14}\selectfont\leftskip=12pt\rightskip=12pt\parfillskip=0pt plus 1fil}
\hypersetup{pdfauthor={HepSIFT authors},pdftitle={HepSIFT - independent author review copy},colorlinks=true,citecolor=black,linkcolor=black,urlcolor=black}
\newcommand{\RepLegendFour}{%
\textbf{a,} The 20 highest reversal scores ($G$) among 740 eligible structures. The dagger marks a post hoc substitution for sorafenib alone. Its single HepG2 profile had one contributing measurement, passed the basic quality filter and lacked a high-quality flag (transcriptional activity score 0). We aggregated the other 739 scores at 1--10~$\mu$M. Supplementary Table~\ref*{SI-tab:screen}b compares the leading compounds under both rules.
Evidence codes summarise the 1 December 2026 review of approvals in other cancers (ONC) or hepatocellular carcinoma (HCC), HCC trial registrations (CLN) and published preclinical HCC studies (PRE). A dash indicates no assigned code. These annotations did not determine rank.
\textbf{b,} Reported 24-h concentrations that reduced the CCK-8 signal by 50\% in HepG2 (circles) and Hep3B (squares), on a logarithmic scale. Ranks follow panel \textbf{a}. Points reproduce labelled estimates from earlier assays. Well measurements and confidence intervals were unavailable. Supplementary Table~\ref*{SI-tab:screen}c lists all seven compounds.}

\newcommand{\RepLegendFive}{%
Each treatment was compared with the RNA sequencing control (NC), with three libraries per group. Spironolactone (SPI) served as the negative-control compound alongside sorafenib (SORA) and tegaserod (TEG).
\textbf{a,} Points represent genes. $n$ counts those with adjusted $P$ values. Red and blue mark increases and decreases at Benjamini--Hochberg adjusted $P<0.05$ and absolute $\log_2$ fold change $\geq1$. Triangles mark values capped at 80.
\textbf{b,} Points represent Hallmark 2020 gene sets. Filled points have FDR $<0.05$ in both contrasts. Sign counts and Spearman correlations include all 50 sets, which overlap in membership.

\textbf{c,} Normalised enrichment scores (NES) for 13 selected sets. Asterisks indicate FDR below 0.05. Supplementary Table~\ref*{SI-tab:enrichment} gives all scores.
\textbf{d,} Running enrichment scores along the TEG versus NC ranking by Wald statistic. Ticks mark gene-set members and dots mark score extrema.}

\newcommand{\RepLegendSixMatched}{%
\textbf{a,} Treatment effects relative to the RNA sequencing control (NC), weighted by the malignant minus adjacent expression difference in 17 patients. Fractions give measured over eligible genes. Positive scores indicate opposition. Tegaserod (TEG), sorafenib (SORA) and the negative-control compound spironolactone (SPI) were each compared with NC.
\textbf{b,} Five Hallmark sets (2025.1.Hs). Grey points show 17 paired differences. Squares and bars show means and 95\% percentile intervals from 10,000 patient bootstrap samples. Treatment bars span 12 single-library omissions. Gene counts use fitted coefficients, whereas weighted scores use group means. Supplementary Table~\ref*{SI-tab:matched}a covers all 50 sets.
\textbf{c,} Patient differences in $\log_2(1+\mathrm{CPM}_{\mathrm{TMM}})$ versus fitted TEG effects. Circles and open squares indicate opposite and matching signs. \textit{XBP1} fell with TEG while \textit{HSPA5} rose. Scores below each plot exclude shared and cell-cycle genes.}

\makeatletter
\def\ps@hepsift{\let\@mkboth\@gobbletwo\let\@oddhead\@empty\let\@evenhead\@empty
\def\@oddfoot{\hfil\normalfont\thepage\hfil}\let\@evenfoot\@oddfoot}
\let\ps@headings\ps@hepsift\let\ps@titlepage\ps@hepsift\let\ps@plain\ps@hepsift
\makeatother
\begin{document}\pagestyle{hepsift}\raggedbottom\nolinenumbers
\title[HepSIFT in hepatocellular carcinoma]{HepSIFT links clonal evidence in hepatocellular carcinoma to single-cell classification and drug-associated expression changes}
\author*[1,2]{\fnm{Zihao} \sur{Zhu}}

\author*[1,2]{\fnm{Xin} \sur{Cao}}

\author[3]{\fnm{Xinyue} \sur{Guan}}

\author[1,2]{\fnm{Haoxuan} \sur{Zhang}}

\author[1,2]{\fnm{Yuehan} \sur{Wang}}

\author[3,4]{\fnm{John Y.-J.} \sur{Shyy}}

\author[1,2]{\fnm{Yang-Chi-Dung} \sur{Lin}}

\author[1,2]{\fnm{Hsi-Yuan} \sur{Huang}}

\author[1,2]{\fnm{Hsien-Da} \sur{Huang}}

\affil[1]{
    \orgdiv{School of Medicine},
    \orgname{The Chinese University of Hong Kong, Shenzhen},
    \orgaddress{
        \street{Longgang District},
        \city{Shenzhen},
        \state{Guangdong},
        \postcode{518172},
        \country{China}
    }
}

\affil[2]{
    \orgdiv{Warshel Institute for Computational Biology,
    School of Medicine},
    \orgname{The Chinese University of Hong Kong, Shenzhen},
    \orgaddress{
        \street{Longgang District},
        \city{Shenzhen},
        \state{Guangdong},
        \postcode{518172},
        \country{China}
    }
}

\affil[3]{
    \orgdiv{School of Computer Science and Technology},
    \orgname{Xi'an Jiaotong University},
    \orgaddress{
        \city{Xi'an},
        \state{Shaanxi},
        \postcode{710049},
        \country{China}
    }
}

\affil[4]{
    \orgdiv{Division of Cardiovascular Medicine,
    Department of Medicine},
    \orgname{University of California San Diego},
    \orgaddress{
        \city{La Jolla},
        \state{CA},
        \postcode{92093},
        \country{USA}
    }
}
\abstract{Distinguishing malignant from nonmalignant cells in hepatocellular carcinoma is challenging because their gene expression profiles can overlap. We developed HepSIFT, a resource and expression classifier based on 478,148 cells from 22 tumour and adjacent liver sample pairs across five studies. We defined 22,393 malignant reference cells using RNA-derived clonal evidence, tissue origin and lineage criteria. Of these, 62.5\% had mixed-lineage annotations. In the external validation cohort (GSE282701), the classifier distinguished malignant references from other tumour lineages with a pooled area under the receiver operating characteristic curve of 0.991. Patient-averaged recall was 98.4\% in the five patients with malignant references. We separately used 17 paired expression profiles to rank compounds by transcriptional reversal. Tegaserod ranked second among 740 eligible structures. Sorafenib ranked fourth after a post hoc substitution of one HepG2 profile and 219th under uniform aggregation. In an earlier RNA sequencing experiment, tegaserod opposed patient differences in E2F targets, the G2M checkpoint and the unfolded protein response. Glycolysis and protein secretion changed in the same direction as in tumours. These results support classification of the defined references and suggest a selective transcriptional response to tegaserod.}
\keywords{Hepatocellular carcinoma, single-cell RNA sequencing, clonal inference, malignant-cell classification, drug repurposing, transcriptional reversal}
\maketitle\clearpage

\section{Introduction}\label{sec:background}
Malignant cells in liver tumours can be difficult to distinguish from the surrounding immune, vascular, stromal and hepatic cells. Single-cell studies of hepatocellular carcinoma (HCC) have described stem-like states, metastatic niches and recurrent expression programmes across patients~\cite{zheng2018heterogeneity,lu2022atlas,guo2024heterogeneity,guo2026correction,xia2026programs}. The composition of the malignant cell population matters for each of these analyses. If a study considers only cells with a clear hepatocyte expression profile, it may miss malignant cells with mixed expression features. Conversely, injured hepatocytes can express genes associated with cancer, and chronic liver disease can support clonal expansion outside a tumour~\cite{tzouanas2026adaptation,brunner2019clonal}.

Several methods address different parts of this problem. Liver atlases place cells in an expression context~\cite{li2023gepliver}. CopyKAT and Numbat use RNA measurements to infer copy-number changes, with Numbat also using allelic information~\cite{gao2021copykat,gao2023numbat}. Expression classifiers can then be applied where clonal inference is impractical. HepScope discriminates hepatocytes using a convolutional network~\cite{go2024hepscope}. The broader classifier scMalignantFinder uses cancer signatures to refine labels across tumour types~\cite{yu2025scmalignantfinder}. Comparing these methods requires a clear account of which cells supplied the positive and comparison groups, how ambiguous cells were treated and how much evidence the reference labels share with the classifiers.

The choice of reference cells also determines which expression changes are attributed to disease. A contrast between bulk tumour and adjacent liver can reflect shifts in cell composition. We therefore asked which expression differences recur between malignant reference cells and hepatic cells from the same patient's adjacent liver. Perturbation profiles can reveal compounds whose effects oppose those differences~\cite{lamb2006connectivity,subramanian2017lincs,chen2017reversal}. Whether the same programmes change in the opposite direction in a separate treatment dataset requires a further comparison.

We developed HepSIFT (Hepatic Single-cell Identification and Filtering) to address these questions in five public HCC studies (Fig.~\ref{fig:overview}). We recorded expression annotations separately from evidence of tumour-associated clones. We used the resulting reference cells first to evaluate an expression classifier and then to construct paired patient profiles for a retrospective compound screen. The latter analysis used the reference labels directly. It did not depend on the accuracy of the classifier. We compared the screen with earlier cell assays and examined both opposing and concordant changes in treatment RNA sequencing.

\clearpage\nolinenumbers
\refstepcounter{figure}\label{fig:overview}
\noindent\makebox[\textwidth][c]{\includegraphics[width=\textwidth,height=223mm,keepaspectratio]{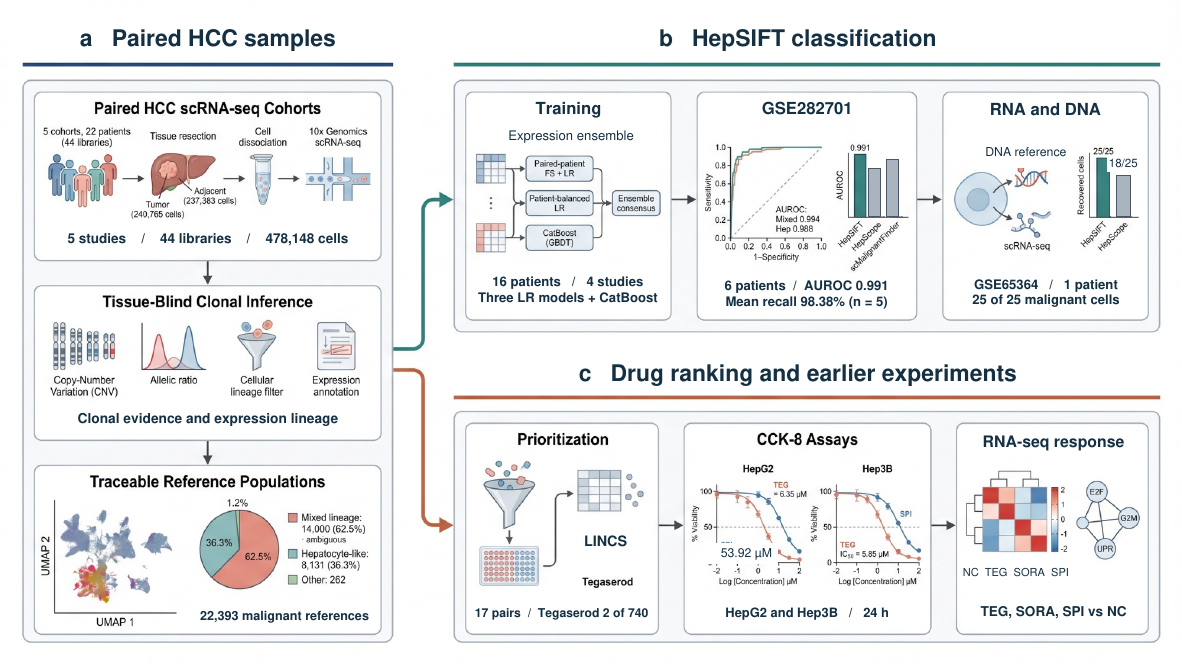}}\par\medskip
{\linespread{1}\fontsize{9.5}{11.7}\selectfont\raggedright
\noindent\textbf{Fig.~\thefigure\enspace Study design.}\par\smallskip
\noindent \textbf{a,} Paired liver samples from five studies supplied malignant and adjacent hepatic reference cells.
\textbf{b,} We developed HepSIFT in 16 patients and applied it retrospectively to six in GSE282701. Five had malignant references for recall estimation. A separate patient provided paired RNA and DNA measurements. LR, logistic regression. AUROC, area under the receiver operating characteristic curve.
\textbf{c,} Twelve development and five application patients contributed paired expression profiles without classifier selection. The cell assays and RNA sequencing preceded the current ranking. The plots in this overview are schematic. Figures~\ref{fig:rep-screen}--\ref{fig:rep-disease} show the measurements and comparisons.\par}

\nolinenumbers
\clearpage

\section{Results}\label{sec:results}
\subsection{Reference cells and expression-based classification}\label{sec:results-dataset-classifier}

\subsubsection{Clonal evidence identifies malignant references across expression annotations}
We analysed 44 libraries from 22 paired patient records across five studies. The retained matrices comprised 240,765 tumour and 237,383 adjacent cells (Table~\ref{tab:cohorts}). Five records had no eligible malignant reference. In GSE242889, the public sample labels differed from the provisional assignments for two records (Supplementary Table~\ref*{SI-tab:patients}). We therefore report counts by study-specific patient record.

\begin{table}[htbp]\centering
\caption{Paired liver samples and reference populations by study}\label{tab:cohorts}
\begingroup\linespread{1.08}\fontsize{9}{11}\selectfont
\setlength{\tabcolsep}{2.1pt}
\begin{tabular*}{\textwidth}{@{\extracolsep{\fill}}lrrrrrrr@{}}
\toprule
 & & & \multicolumn{2}{c}{All cells} & \multicolumn{2}{c}{Reference cells} & Pairs with\\
\cmidrule(lr){4-5}\cmidrule(lr){6-7}
Study & Pairs & Libraries & Tumour & Adjacent & Malignant & Adjacent hepatic & malignant cells\\\midrule
GSE242889 & 4 & 8 & 64,728 & 78,148 & 2,083 & 660 & 2/4\\
GSE290298 & 4 & 8 & 44,017 & 46,220 & 4,590 & 3,480 & 3/4\\
GSE299340 & 5 & 10 & 41,768 & 38,946 & 3,064 & 823 & 4/5\\
GSE326201 & 3 & 6 & 15,027 & 11,937 & 2,259 & 1,106 & 3/3\\
\midrule
GSE282701 & 6 & 12 & 75,225 & 62,132 & 10,397 & 1,110 & 5/6\\
\midrule
Total & 22 & 44 & 240,765 & 237,383 & 22,393 & 7,179 & 17/22\\
\bottomrule
\end{tabular*}\par\smallskip\raggedright
The first four studies contributed 16 development pairs, including three from GSE326201. Supplementary Table~\ref*{SI-tab:patients} identifies the 17 pairs used for expression analysis and reports eligible adjacent hepatic cell counts.

\par\endgroup\end{table}

Of 53,787 initial core candidates in tumours, 52,734 passed further lineage and quality checks. Of these, 22,557 showed fingerprint linkage in both clonal analyses. Requiring linkage to the cell's own clone in at least one analysis left 22,393 malignant references from 17 patients. Among these cells, 14,000 (62.52\%) had mixed-lineage expression, 8,131 (36.31\%) were hepatocyte-like and 262 (1.17\%) had other annotations (Fig.~\ref{fig:identity}a--e). A restriction to hepatocyte-like cells would have excluded 14,262 malignant references. Mixed-lineage annotation records competing transcriptional signals and leaves the cells' developmental origins unresolved. We retained separate categories for insufficient evidence (30,341 cells), conflicting evidence (24,459) and other unselected cells (163,572). In patient 282-P011, 2,604 of the 3,811 tumour cells assigned to clone C3 met the full reference criteria (Supplementary Fig.~\ref*{SI-fig:clone}).

Of 237,383 adjacent cells, 49,697 lacked an assessment record and 99,581 did not meet the entry criteria. Among the remaining 88,105 cells, 7,392 had hepatic support (Fig.~\ref{fig:identity}f--h). We could exclude the mapped tumour fingerprint in 813 of these cells. Exclusion remained uncertain in 6,579. All 813 cells in the first group and 6,366 in the second qualified as local comparators.

\clearpage\nolinenumbers
\refstepcounter{figure}\label{fig:identity}
\vspace*{-8mm}\noindent\makebox[\textwidth][c]{\includegraphics[width=\textwidth,height=230mm,keepaspectratio]{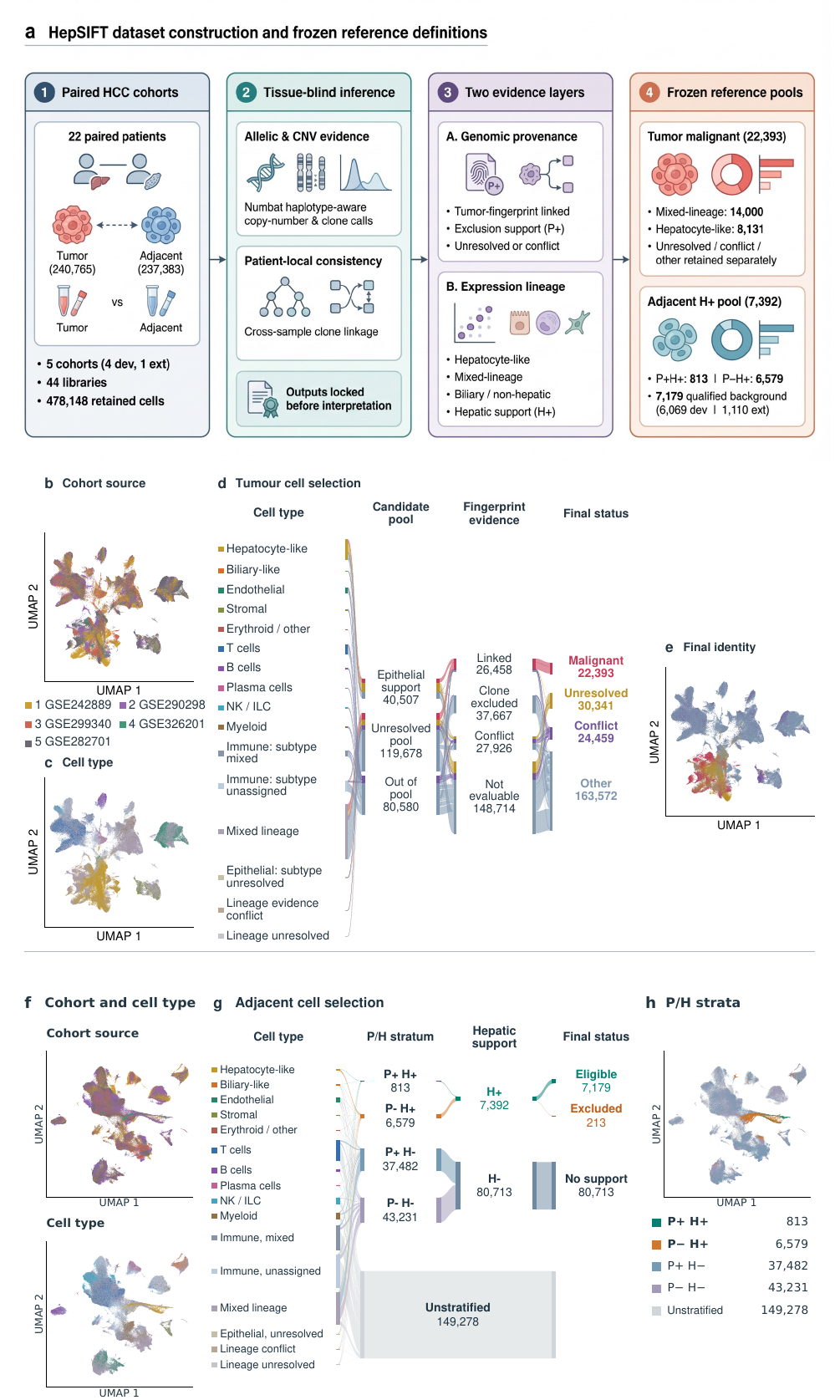}}\par\medskip
{\linespread{1}\fontsize{9.5}{11.7}\selectfont\raggedright
\noindent\textbf{Fig.~\thefigure\enspace Reference selection in tumour and adjacent liver.}\par\smallskip
\noindent \textbf{a,} Evidence used to define reference groups. \textbf{b--e,} Tumour cells by study, lineage, selection stage and final status. \textbf{f--h,} Adjacent cells by study and lineage, selection stage and stratum. P denotes fingerprint exclusion and H hepatic support. Cells outside the assessment set were not stratified. Plus indicates support, minus insufficient support. Flow widths denote cell counts. Within each tissue, UMAPs share coordinates derived from 3,000 variable genes and 50 Harmony-adjusted principal components. NK, natural killer cells. ILC, innate lymphoid cells.\par}

\nolinenumbers
\clearpage

\subsubsection{Classifier development and cutoff selection}
Four studies supplied 11,996 malignant and 6,069 adjacent hepatic references for training. We set the application cutoff using leave-one-patient-out scores from 16 patients. All 14,701 eligible tumour cells in GSE242889 had scores but lacked the complete 329-gene panel required for lineage exclusion.

Against adjacent hepatic references, the mean within-patient area under the receiver operating characteristic curve (AUROC) was 0.9984 with patients held out and 0.9973 with studies held out (Supplementary Table~\ref*{SI-tab:development}a).

For the application cutoff, we limited mean positivity in other tumour lineages. Supplementary Fig.~\ref*{SI-fig:thresholds} shows how recall varied with the cutoff. At this cutoff, the lineage rule reduced mean positivity in other lineages from 8.02\% to 1.80\% and removed 15 malignant calls (Supplementary Table~\ref*{SI-tab:development}b). Cutoff selection and assessment used the same predictions.

\subsubsection{Retrospective evaluation in GSE282701 and a paired RNA--DNA case}
We applied HepSIFT (Fig.~\ref{fig:classifier}a) to 137,357 cells in GSE282701. This study informed earlier rule checks but contributed no data to fitting or cutoff selection. Both libraries from 282-P014 fell below the expression concordance threshold of 0.90 (tumour $r=0.884$, adjacent $r=0.889$). We retained this patient, who contributed 7,636 other-lineage tumour cells and no malignant references (Supplementary Table~\ref*{SI-tab:patients}).

For 10,397 malignant references versus 24,255 other-lineage tumour cells, pooled AUROCs were 0.991 for HepSIFT, 0.779 for HepScope and 0.924 for scMalignantFinder. Against the same comparison cells, HepSIFT achieved AUROCs of 0.988 for 4,000 hepatocyte-like and 0.994 for 6,320 mixed-lineage malignant references (Fig.~\ref{fig:classifier}b).

HepSIFT selected 10,164 of 10,397 malignant references (97.76\% pooled). Across five patients, mean recall was 98.38\% overall, 97.41\% for hepatocyte-like and 99.00\% for mixed-lineage references. Individual recall ranged from 94.93\% (2,472/2,604) to 100\% (49/49). One patient contributed only two hepatocyte-like references. Of 77 malignant references outside these two groups, 50 were selected (64.94\%).

Across six patients, mean positivity in other lineages was 0.45\% in tumour (24,255 cells) and 0.09\% in adjacent tissue (31,416 cells) (Fig.~\ref{fig:classifier}c). The rule reduced positive calls from 3,005 to 132 and from 376 to 32, respectively, without losing malignant calls. Applying the rule to the other classifiers also reduced other-lineage tumour calls but removed one malignant call for each classifier (Supplementary Fig.~\ref*{SI-fig:controls}a,b).

Four patients contributed hepatocyte-like cells to both reference groups (3,998 malignant and 494 adjacent). The mean within-patient HepSIFT AUROC was 0.9998, although tissue origin coincided with class (Supplementary Fig.~\ref*{SI-fig:controls}c).

HepSIFT selected 3 of 28 adjacent cells with tumour fingerprint support, all from 282-P012, and 5 of 173 with clonal context alone (Fig.~\ref{fig:classifier}d). In five patients, the 28 fingerprint-supported cells separated poorly from 27,725 other-lineage cells (pooled AUROC 0.433, mean within-patient AUROC 0.517, Supplementary Fig.~\ref*{SI-fig:controls}d). Their malignant status remains uncertain.

In a separate patient from GSE65364~\cite{hou2016triple}, HepSIFT and scMalignantFinder selected all 25 DNA-supported malignant cells and HepScope selected 18. None selected Ca\_26, the remaining cell (Fig.~\ref{fig:classifier}e). Its putatively nonmalignant status provides no confirmed normal comparator.

\clearpage\nolinenumbers
\refstepcounter{figure}\label{fig:classifier}
\noindent\makebox[\textwidth][c]{\includegraphics[width=\textwidth,height=211mm,keepaspectratio]{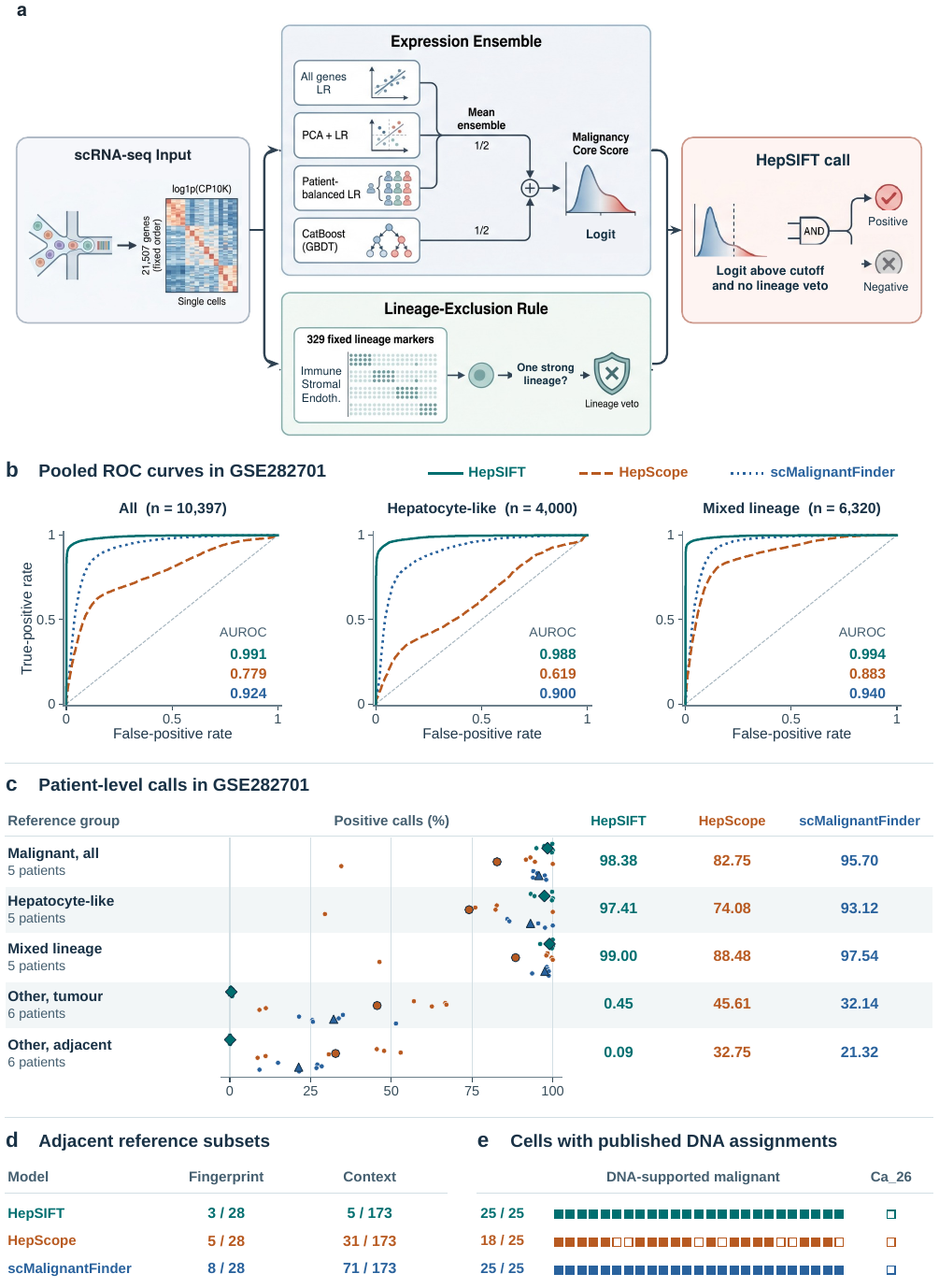}}\par\medskip
{\linespread{1}\fontsize{9.5}{11.7}\selectfont\raggedright
\noindent\textbf{Fig.~\thefigure\enspace HepSIFT classification and performance.}\par\smallskip
\noindent \textbf{a,} The mean of three logistic regression (LR) scores and the CatBoost score carry equal weight. A positive call requires a logit above the cutoff and no lineage veto. PCA, principal component analysis. GBDT, gradient-boosted decision trees.
\textbf{b,} Continuous scores before lineage exclusion, each against 24,255 other-lineage tumour cells. Diagonals indicate chance.
\textbf{c,} Small points show individual patients and large symbols show patient means~\cite{lord2020superplots}. Comparators use default calls. Excluded cells remain in the denominators.
\textbf{d,} Calls among adjacent cells with fingerprint support or clonal context alone.
\textbf{e,} Filled squares indicate positive calls for paired cells Ca\_01 to Ca\_26 in the row order of \textbf{d}. The first 25 had DNA evidence of malignancy.\par}

\nolinenumbers
\clearpage
\subsection{From paired liver profiles to drug-associated expression changes}\label{sec:results-repurposing}

\subsubsection{Tegaserod ranks second in a retrospective screen}\label{sec:rep-results-screen}
Using the HepSIFT reference labels, we compared malignant cells with adjacent hepatic cells from the same patient. Seventeen patients had both populations and contributed equally to the expression signature (D17). Twelve came from the development cohorts and five from GSE282701 (Supplementary Table~\ref*{SI-tab:patients}). Classifier scores played no part in selecting these cells.

To find perturbations that opposed the patient differences, we restricted the query to genes measured directly by the Library of Integrated Network-based Cellular Signatures (LINCS) L1000 assay~\cite{subramanian2017lincs}. Of 967 shared genes, 285 had higher and 44 had lower expression in malignant cells under the screening criteria. We used the DrugRepoBank approach~\cite{huang2024drugrepobank} to score reversal across 17,367 structures. We then ranked 740 structures that met the indication and evidence criteria in Supplementary Table~\ref*{SI-tab:screen}a.

Thonzonium bromide ranked first ($G=3.919$) and tegaserod (TEG) second ($G=3.499$). Sorafenib (SORA), an established treatment for hepatocellular carcinoma~\cite{llovet2008sorafenib}, ranked fourth ($G=3.070$) when we used a single HepG2 profile (10~$\mu$M, 24~h) for SORA alone (Fig.~\ref{fig:rep-screen}a). This post hoc substitution left the first three ranks and the scores of all 739 other structures unchanged. With the same aggregation rule for all compounds, SORA ranked 219th ($G=0.419$ across 353 profiles in 103 cell backgrounds, Supplementary Table~\ref*{SI-tab:screen}b).

An earlier screen of 1,014 compounds informed the choice of six compounds for comparison with SORA in cell assays (Supplementary Table~\ref*{SI-tab:screen}c). In 24-h Cell Counting Kit-8 (CCK-8) assays, the reported IC$_{50}$ estimates in HepG2 and Hep3B cells were 6.35 and 5.85~$\mu$M for TEG, 4.91 and 7.74~$\mu$M for SORA, and 53.92 and 81.75~$\mu$M for spironolactone (SPI, rank 399). Mirtazapine (MIR, rank 507) did not reduce the signal by 50\% at concentrations up to 64~$\mu$M (Fig.~\ref{fig:rep-screen}b). Replicate counts and uncertainty estimates were unavailable.

\subsubsection{Negative enrichment of cell-cycle and stress-response genes after TEG exposure}\label{sec:rep-results-modules}
SPI served as the negative-control compound. Treatment RNA sequencing comprised three coded libraries each for TEG, SORA, SPI and a separate control group (NC). Relative to NC, 657 genes met the differential expression criteria for TEG (442 higher and 215 lower), 2,246 for SORA and 421 for SPI (Fig.~\ref{fig:rep-modules}a).

We compared the three responses across the 50 Hallmark gene sets in the Molecular Signatures Database (MSigDB)~\cite{liberzon2015hallmark}. Normalised enrichment scores (NES) had matching signs for 42 of 50 sets between TEG and SORA (17 positive and 25 negative, Spearman $\rho=0.804$) and for 26 between TEG and SPI ($\rho=0.471$, Fig.~\ref{fig:rep-modules}b). Of the 28 sets enriched at a false discovery rate below 0.05 in both the TEG and SORA contrasts, 26 had matching signs.

TEG showed negative enrichment of E2F targets (NES $-2.59$), the G2M checkpoint ($-2.57$) and the unfolded protein response (UPR, $-2.29$). Hypoxia ($+2.36$) and glycolysis ($+2.08$) showed positive enrichment (all false discovery rates below 0.05, Fig.~\ref{fig:rep-modules}c,d and Supplementary Table~\ref*{SI-tab:enrichment}). SORA also showed negative enrichment of E2F targets, the G2M checkpoint and the UPR.

\clearpage\subsubsection{TEG opposes the increase in cell-cycle gene expression seen in malignant cells}\label{sec:rep-results-disease}
We compared patient and treatment differences gene by gene using the stricter D17 signature. Positive scores indicate changes opposite to the patient difference. TEG scored $+0.106$ for genes elevated in malignant cells (1,364 of 1,404 measured) and $+0.093$ for genes with lower expression (99 of 198 measured). In the latter group, 54 genes changed in the opposite direction and two genes, \textit{PLAC8} and \textit{GMFG}, accounted for 61.5\% of the net score. SORA and SPI also opposed the increase in the higher-expression set ($+0.168$ and $+0.020$). Both followed the patient direction for the lower-expression set ($-0.332$ and $-0.122$, Fig.~\ref{fig:rep-disease}a).

We next compared the same measured genes within each Hallmark set in patients and treatment libraries. Of 50 sets, 49 shared at least 15 measured genes (Supplementary Table~\ref*{SI-tab:matched}a). E2F targets, the G2M checkpoint and the UPR had higher mean expression in malignant cells in all 17 pairs. Across the 108 measured UPR genes, the mean patient difference was $+0.524$ on the log$_2$ expression scale (95\% bootstrap confidence interval 0.383 to 0.675). TEG opposed each difference ($+0.207$, $+0.156$ and $+0.080$, respectively). The UPR effect ranged from $+0.071$ to $+0.093$ when we omitted each of the 12 libraries in turn. SPI also opposed the UPR increase ($+0.091$). Protein secretion ($-0.049$) and glycolysis ($-0.067$) changed in the patient direction (Fig.~\ref{fig:rep-disease}b). 

Within the UPR, 70 of 108 genes changed in the opposite direction to the patient difference. \textit{XBP1} changed in opposite directions whereas \textit{HSPA5} increased in both comparisons. After removing shared and cell-cycle genes, the scores remained positive for the UPR ($+0.074$) and negative for protein secretion ($-0.059$, Fig.~\ref{fig:rep-disease}c). The direction of the TEG effect for each of the five displayed sets also persisted across study omissions, changes in the adjacent reference and alternative count estimates (Supplementary Table~\ref*{SI-tab:matched}b).

\clearpage\nolinenumbers
\refstepcounter{figure}\label{fig:rep-screen}
\noindent\includegraphics[width=\textwidth]{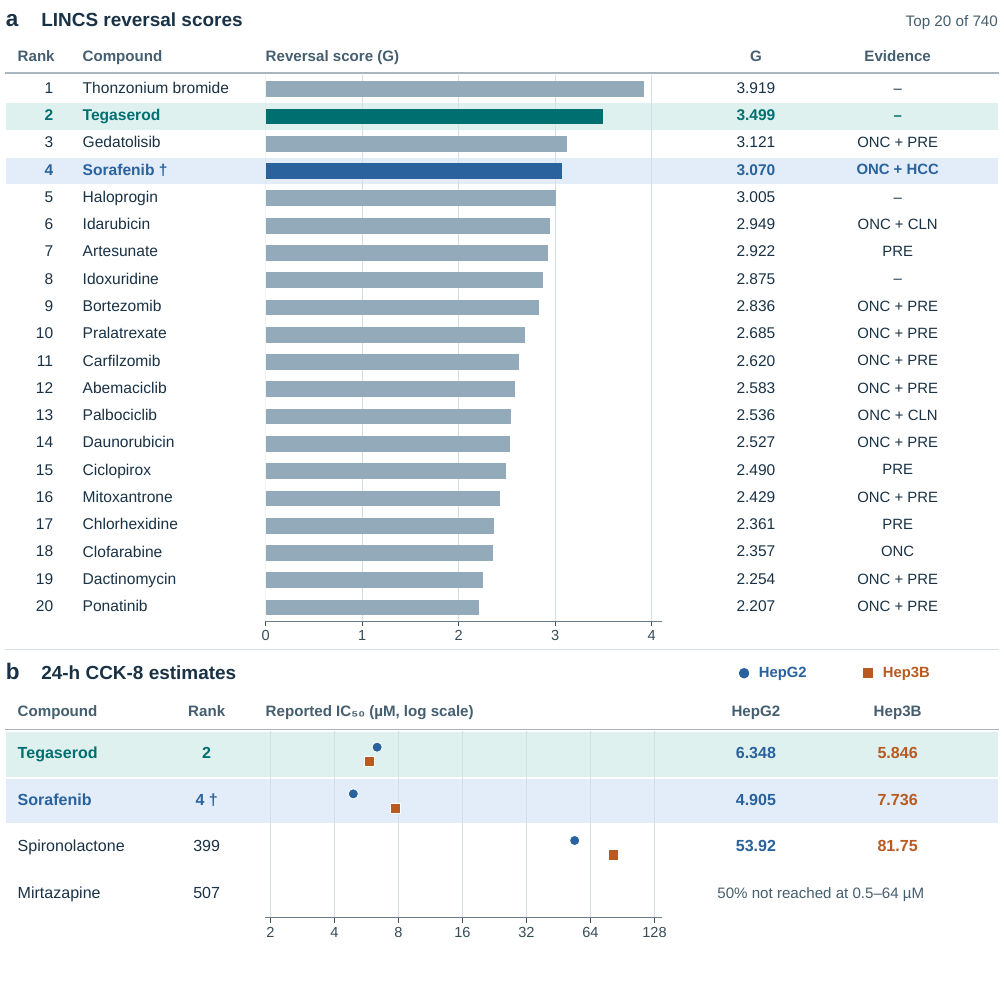}\par\medskip
{\linespread{1}\fontsize{9.5}{11.7}\selectfont\raggedright
\noindent\textbf{Fig.~\thefigure\enspace Reversal ranks and 24-h CCK-8 measurements in two liver tumour cell lines.}\par\smallskip
\noindent\RepLegendFour\par}
\nolinenumbers
\clearpage\nolinenumbers
\refstepcounter{figure}\label{fig:rep-modules}
\noindent\includegraphics[width=\textwidth]{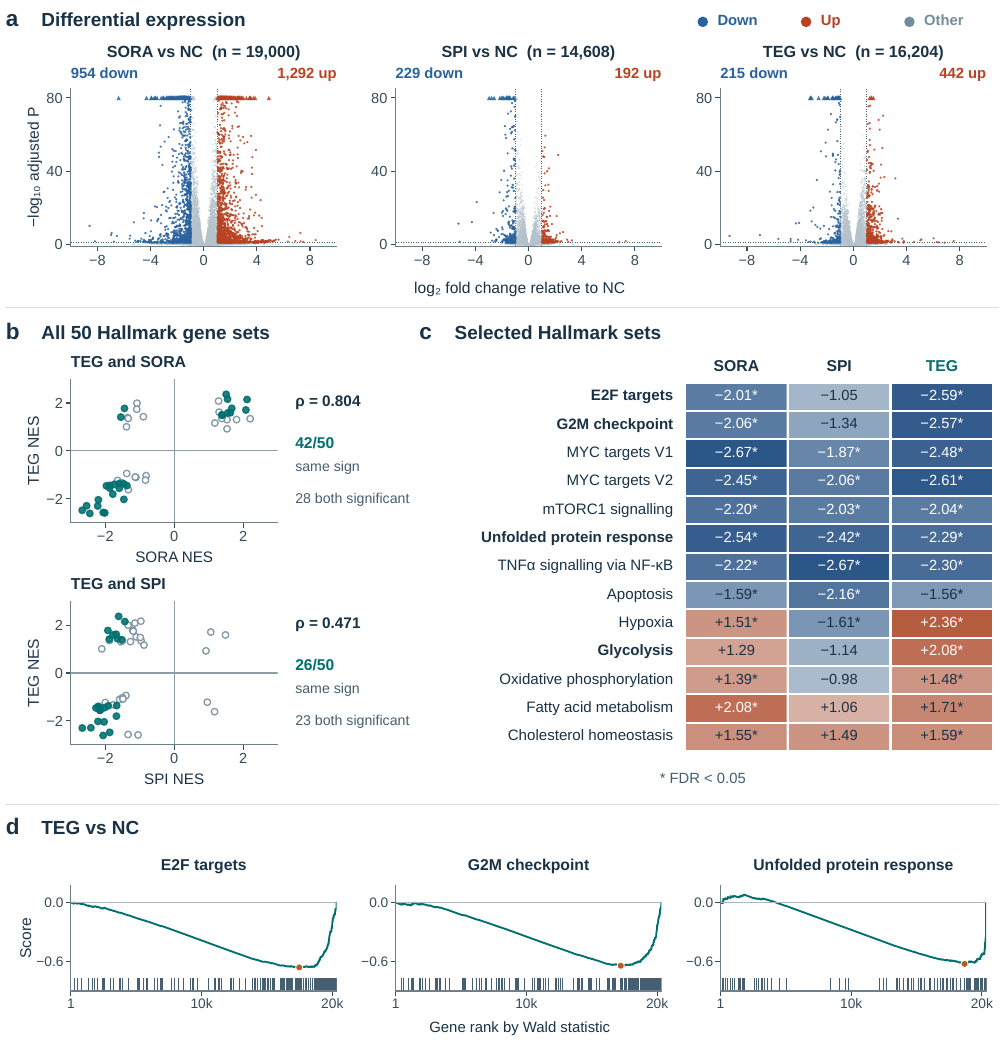}\par\medskip
{\linespread{1}\fontsize{9.5}{11.7}\selectfont\raggedright
\noindent\textbf{Fig.~\thefigure\enspace Transcriptional responses to three compounds across 50 Hallmark gene sets.}\par\smallskip
\noindent\RepLegendFive\par}
\nolinenumbers
\clearpage\nolinenumbers
\refstepcounter{figure}\label{fig:rep-disease}
\noindent\includegraphics[width=\textwidth]{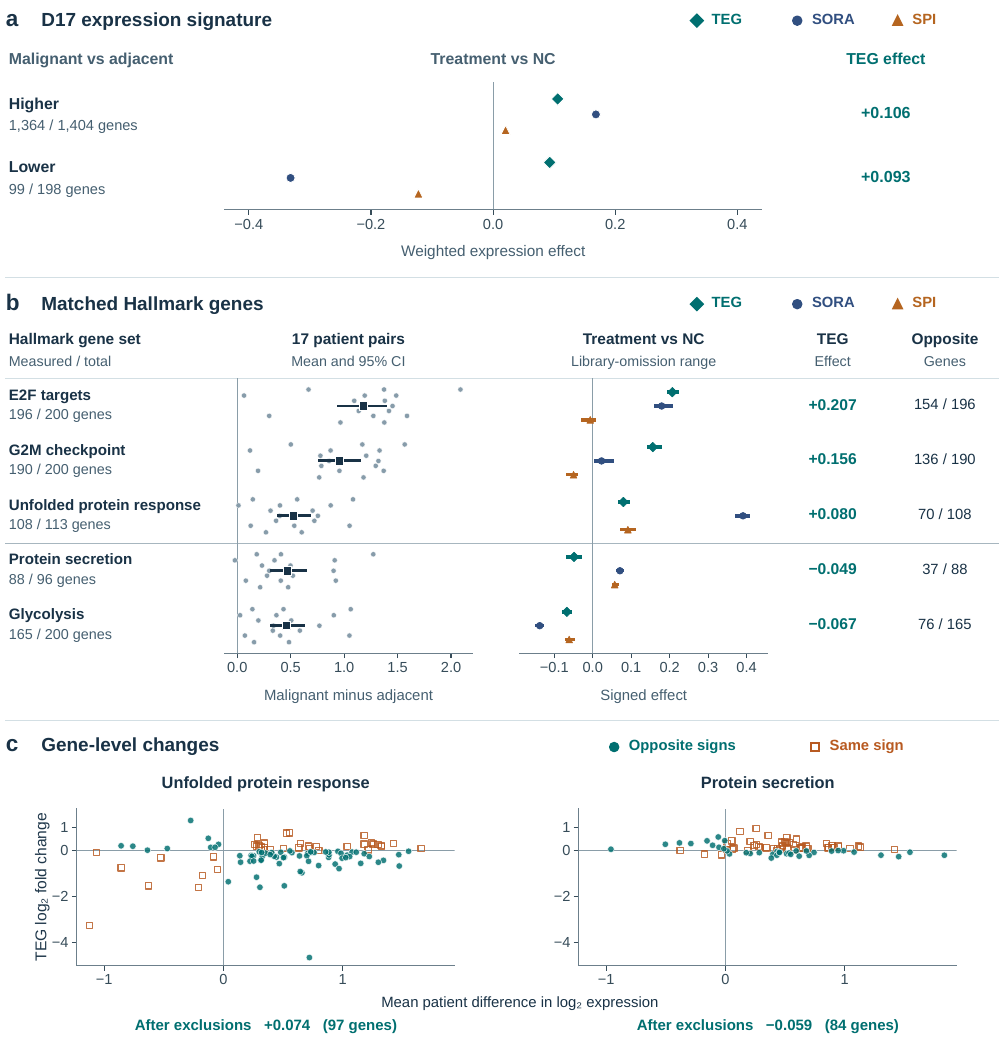}\par\medskip
{\linespread{1}\fontsize{9.5}{11.7}\selectfont\raggedright
\noindent\textbf{Fig.~\thefigure\enspace Patient and treatment differences across matched genes.}\par\smallskip
\noindent\RepLegendSixMatched\par}
\nolinenumbers
\clearpage

\begingroup\linespread{1.16}\selectfont
\section{Discussion}\label{sec:discussion}
Nearly two thirds of malignant references had mixed-lineage expression. Restricting the analysis to hepatocyte-like cells would have excluded most of this population. In GSE282701, HepSIFT distinguished malignant references from other tumour lineages, but evidence within the hepatic lineage was limited. We used the reference cells independently of classifier scores to rank compounds. The ranks depended on which perturbation profiles we used. TEG opposed the increases in E2F and G2M expression seen in malignant cells, whereas glycolysis and protein secretion changed in the same direction as in the patient samples.

The reference labels remain conditional on several sources of evidence. Copy number, allelic imbalance, marker expression and classifier features all draw on RNA measurements. These dependencies matter when assessing copy-number inference in cancer single-cell data~\cite{song2025benchmark}. A mixed-lineage annotation can arise from biological or technical sources. Neither a clonal assignment nor proximity on an expression map resolves the origin of every mixed profile. The requirement for clonal support also limits what can be inferred about cells with weak or undetectable genomic signals.

HepSIFT showed high discrimination in GSE282701 when the comparison group comprised other tumour lineages. Part of this discrimination may reflect lineage differences between the two groups. The marker rule removed many positive calls in the comparison group, whose definition also used lineage evidence. Fixed-call comparisons with HepScope and scMalignantFinder additionally reflect different operating points and intended populations. Within the hepatocyte-like annotation, only four patients had both malignant and qualified adjacent references (Supplementary Fig.~\ref*{SI-fig:controls}c). Uneven assessment coverage may affect the composition of the adjacent group. Fingerprint exclusion was uncertain for most comparators, limiting inference about specificity for healthy hepatocytes.

The recall in GSE282701 may reflect its mix of patients and references. We had examined this cohort previously. The two libraries below the expression agreement threshold contributed to the comparison groups but did not enter the paired signature. Conflicting sample labels in GSE242889 and possible donor overlap between studies limit donor-level interpretation. The paired RNA--DNA case supports positive calls in one patient. Testing discrimination within the hepatic lineage will require same-cell DNA measurements in more patients with confirmed malignant and nonmalignant hepatocytes.

Reversal ranks depended on the cellular context. TEG ranked second across seven profiles from six non-hepatic backgrounds. SORA ranked fourth with one post hoc HepG2 profile and 219th under common aggregation. The single profile lacked replicate support and had a transcriptional activity score of zero. We explored multiple queries. An earlier screen informed assay selection, and a separate ranking tuned to SORA and TEG after the assays did not contribute to Fig.~\ref{fig:rep-screen}. The screen therefore provides no prospective performance estimate.

The reported CCK-8 concentrations for TEG and SORA fell in a similar range, but their ordering differed between the two cell lines. Tetrazolium reduction depends on cellular metabolism~\cite{xie2018wst}. Without the original well measurements and replicate structure, these estimates cannot establish equivalent potency or distinguish cytostasis from cell death. HepG2 also has a reported hepatoblastoma origin~\cite{lopez2009hepg2}, which limits extrapolation to adult HCC. Prior work on TEG in melanoma models~\cite{liu2020tegaserod} does not establish activity in patients with HCC. Its historical gastrointestinal indication and subsequent US withdrawal are relevant to the interpretation of the compound list~\cite{fda2019zelnormlabel,fda2022zelnormwithdrawal}.

The clearest transcriptional correspondence concerned proliferation. TEG opposed the increases in E2F and G2M expression observed across all paired records. The UPR showed a smaller opposing effect and included genes with different directions of response. Protein secretion and glycolysis continued in the direction seen in malignant references. The lower-expression arm of the signature was particularly sensitive to gene coverage, with half of its genes measured and two genes contributing most of the net score. In addition, the treatment records do not establish independent cultures or matched exposure conditions. Shared changes can reflect general stress or growth suppression, and these data cannot identify a shared drug mechanism.

HepSIFT links each classification result and expression contrast to its reference cells. Extending these findings beyond the defined populations will require independent cellular references and treatment experiments with documented exposures and biological replicates.
\par\endgroup\clearpage

\begingroup\linespread{1.13}\selectfont
\section{Methods}\label{sec:methods}
\subsection{Cohorts and reference cell definitions}
We matched paired tumour and adjacent liver profiles to public records by library, run and cell identifier (Supplementary Table~\ref*{SI-tab:patients}). We developed HepSIFT in four studies~\cite{li242889,lu290298,hou299340,neo326201} and applied the fixed classifier to GSE282701~\cite{liu282701}. We fitted Harmony and UMAP separately by tissue for display~\cite{korsunsky2019harmony,becht2019umap}.

We inferred within-patient clones from RNA copy-number and allelic profiles using Numbat~\cite{gao2023numbat}, with tissue labels withheld. Candidates required at least five informative polymorphisms, a copy-number alteration probability of at least 0.5 and a primary clone with at least 50 qualifying cells.

We compared tissue origin inside and outside each clone (candidates inside, evaluable cells outside), requiring 50 or more cells per group and 50 or more adjacent cells overall. Within patients, we applied Holm correction to both tails of Fisher's exact test across distinct clone memberships in the primary and sensitivity analyses. Undersized comparisons entered the correction at $P=1$. Tumour enrichment required at least 50 tumour candidates, a lower exact 95\% confidence limit above 1 for the odds ratio and adjusted one-sided $P\leq0.05$.

Non-neutral genomic segments and their states defined each clone's fingerprint. Sensitivity clones had to share a candidate with an enriched primary clone. Fingerprint linkage required at least five informative allelic counts and a posterior probability of at least 0.90 for the clone or a matching event. Malignant references required tumour origin, enrichment and linkage in both analyses, with linkage to the cell's own enriched clone in at least one. We excluded low-quality or conflicting assignments and clear immune, endothelial, stromal or erythroid identities.

We assigned lineages using SingleR~\cite{aran2019singler}, two liver references~\cite{macparland115469,sugimoto2025rspo3}, markers and cluster agreement. Competing signals indicated mixed lineage. In adjacent liver, we excluded cells with tumour evidence or a clear alternative lineage. Hepatic support (H+) came from prior annotation, individual predictions or cluster agreement. Fingerprint exclusion (P+) required a neutral posterior $\geq0.90$ and at least five informative counts for each fingerprint in both analyses. We retained H+ cells with supported (A) or uncertain (C) exclusion after identity and quality checks.

\subsection{Classifier training and evaluation}
\noindent\textbf{Patient-consistent feature selection.} We normalised each cell's counts over 21,507 shared genes to 10,000 and applied the natural logarithm after adding one. We held out one patient or study at a time and estimated scaling parameters, gene ranks and projections within each training fold~\cite{varma2006bias}. For gene $g$, let $d_{ig}$ denote the paired expression difference (malignant minus adjacent hepatic references) for patient $i$ among the $N$ training patients with both reference groups. We ranked genes by
\begin{equation}\label{eq:hepsift-feature}
S_g = \underbrace{\left|\frac{1}{N}\sum_{i=1}^{N}d_{ig}\right|}_{\text{Effect magnitude}}
\cdot \underbrace{\left|\frac{1}{N}\sum_{i=1}^{N}\operatorname{sgn}(d_{ig})\right|}_{\text{Directional consistency}} .
\end{equation}

\noindent\textbf{Ensemble prediction.} Two logistic models ($f_1,f_2$) used all nonconstant genes. A third ($f_3$) used up to 64 weighted principal components of the 2,000 highest-ranked genes. All three used an L2 penalty of 0.01. CatBoost 1.2.10 ($f_4$) used these 2,000 genes directly (depth 6, 400 iterations, learning rate 0.05, L2 leaf penalty 3). We weighted patients equally, then classes within patients, reversing this order for one full logistic model. For a cell with expression profile $\mathbf{x}$, we gave the mean logistic score and the CatBoost score equal weight:
\begin{equation}\label{eq:hepsift-ensemble}
s(\mathbf{x})=\sum_{m=1}^{4}w_m f_m(\mathbf{x}),\qquad
\mathbf{w}=\left(\tfrac16,\tfrac16,\tfrac16,\tfrac12\right).
\end{equation}

\begin{samepage}
\noindent\textbf{Constrained threshold selection.} Using three inner patient folds, we chose the lowest core logit cutoff $t_{\mathrm{core}}$ with mean positivity at most 5\% in adjacent hepatic references. We then selected the application cutoff using leave-one-patient-out predictions. For population $c$, let $\mathcal{P}_c$ contain the patients with at least one cell in $c$, and let $n_{ic}$ be the number of such cells in patient $i$. At cutoff $t$, we averaged the fraction of positive calls after lineage exclusion across patients, retaining all cells in the denominators:
\begin{equation}\label{eq:hepsift-rate}
\widehat R_c(t)=\frac{1}{|\mathcal{P}_c|}\sum_{i\in\mathcal{P}_c}
\frac{1}{n_{ic}}\sum_{j=1}^{n_{ic}}\widehat y_t(\mathbf{x}_{icj}),
\end{equation}
where $\widehat y_t$ is the binary rule below and $\mathbf{x}_{icj}$ denotes the profile of cell $j$ in this group. We considered other tumour lineages collectively and immune, endothelial and stromal cells separately. Let $\mathcal C$ denote these four groups and $\mathcal T$ the candidate cutoffs. We selected the smallest cutoff satisfying all four constraints,
\begin{equation}\label{eq:hepsift-cutoff}
t^*=\min\left\{t\in\mathcal T : t\geq t_{\mathrm{core}},\quad
\max_{c\in\mathcal C}\widehat R_c(t)\leq 0.05\right\}.
\end{equation}
\end{samepage}

\noindent\textbf{Lineage-aware decision rule.} Let $\ell(\mathbf{x})$ denote the logit of the ensemble score. We set $V(\mathbf{x})=1$ when all 329 markers were measured and the only strong programme was immune, endothelial or stromal, and $V(\mathbf{x})=0$ otherwise. A strong programme required detection of at least two panel genes and three reference genes. We applied the following rule at $t=t^*$ for the final calls:
\begin{equation}\label{eq:hepsift-call}
\widehat y_t(\mathbf{x})=\begin{cases}
1, & \text{if }\ell(\mathbf{x})>t\text{ and }V(\mathbf{x})=0,\\
0, & \text{otherwise}.
\end{cases}
\end{equation}

\noindent\textbf{Evaluation protocol.} We compared HepScope (score $>0.5$) and scMalignantFinder (default calls) on the same cells~\cite{go2024hepscope,yu2025scmalignantfinder}. We retained all reference cells in denominators and averaged rates across eligible patients. Within-patient AUROCs required both classes. For GSE65364~\cite{hou2016triple}, we processed RNA reads with fastp and STAR against GRCh38 (GENCODE v46)~\cite{chen2018fastp,dobin2013star} and compared calls with published DNA assignments.

\clearpage\subsection{Paired expression and compound ranking}
For each of 17 patients, we summed counts separately for malignant references and qualified adjacent hepatic cells. We normalised each pair by the trimmed mean of M-values (TMM) in edgeR 4.4.0, using adjacent liver as the reference~\cite{robinson2010tmm,robinson2010edger}. Across 20,706 genes, $d_g$ denotes the mean paired difference for gene $g$ in $\log_2(1+\mathrm{CPM})$ (malignant minus adjacent). We required at least one count per million (CPM) in either population in nine or more pairs and $|d_g|\geq0.5$. We required agreement with the sign of $d_g$ in at least 15 of 17 pairs for D17 and 13 of 17 for the LINCS query, which used only measured landmark genes.

We scored LINCS Level~5 profiles at 1--10~$\mu$M with six DrugRepoBank measures~\cite{subramanian2017lincs,huang2024drugrepobank}. We took successive medians across repeat profiles, doses and times, then averaged cell backgrounds equally. We standardised each measure using the mean and sample standard deviation of 30,460 chemical groups scored across all doses and calculated
\[
G=-\big(z_0+2z_1+2z_2+2z_{\mathrm{Zhang}}+z_{\mathrm{KS}}+0.5z_{\mathrm{XSum}}\big)/6.
\]
The first three terms use gene set enrichment analysis (GSEA) weights 0, 1 and 2. KS denotes Kolmogorov--Smirnov. XSum used 150 genes per tail.

We matched structures by full InChIKey to the October 2026 US Orange Book and DrugCentral. A targeted PubMed search using drug names and aliases assessed tumour endpoints through 27 November 2026. We ranked the union of both eligibility lists (Supplementary Table~\ref*{SI-tab:screen}a) by descending $G$, averaging tied ranks. For Fig.~\ref{fig:rep-screen}, we replaced only the sorafenib aggregate with a single HepG2 profile selected post hoc, retaining the same standardisation.

\subsection{Cell assays and treatment profiles}
HepG2 and Hep3B cells from The Chinese University of Hong Kong were seeded in 96-well plates (10,000 per well) and exposed to compounds for 24~h after 48~h of culture. Only summary CCK-8 estimates were available. We used spironolactone as the negative-control compound in the retrospective comparison. The separate RNA sequencing records identified three libraries per group but did not establish cell line, exposure conditions or culture independence.

Archived DESeq2 contrasts against the RNA sequencing control group (NC) covered 20,603 genes with more than ten RSEM counts across 12 libraries~\cite{li2011rsem,love2014deseq2}. Differential expression required absolute $\log_2$ fold change $\geq1$ and Benjamini--Hochberg adjusted $P<0.05$ within contrast. For preranked GSEA of Hallmark 2020 sets~\cite{liberzon2015hallmark,subramanian2005gsea,fang2023gseapy}, we retained the Wald statistic with greatest absolute value per symbol (20,329 symbols). GSEApy 1.3.0 used weight 1, set sizes 15--500, 1,000 gene-set permutations and seed 2026.

\subsection{Matched genes and statistical analysis}
For Fig.~\ref{fig:rep-disease}, we applied edgeR \texttt{filterByExpr}, TMM and limma--voom~\cite{law2014voom} to treatment counts. Hallmark 2025.1.Hs symbols required unique, exact matches to eligible Ensembl genes in both datasets. For each D17 arm or Hallmark set with at least 15 matched genes, we calculated
\[
-\frac{\sum_g d_g\Delta_g}{\sum_g|d_g|},
\]
where $\Delta_g$ is the difference in mean log$_2$ CPM between treatment and control. Positive values indicate opposition. For individual genes, a negative product of $d_g$ and the fitted voom coefficient indicated opposition. We varied the comparator and count source and omitted one library or study at a time. For Fig.~\ref{fig:rep-disease}c, we removed shared genes and genes in three cell-cycle sets (MP04, E2F and G2M).

We calculated 95\% percentile intervals from 10,000 patient resamples. For each matched Hallmark set, we averaged gene differences within patients and compared the absolute mean across patients with all $2^{17}$ paired sign reversals. Benjamini--Hochberg correction covered 50 sets, assigning $P=1$ to the unavailable set for adjustment only.

\par\endgroup\clearpage

\section*{Data availability}
The five single-cell study series are available in the Gene Expression Omnibus (GEO) under GSE242889, GSE290298, GSE299340, GSE326201 and GSE282701. Same-cell RNA and DNA measurements are available under GSE65364. The expression references are GSE115469 and GSE256398. Supplementary Table~\ref*{SI-tab:patients} lists the sample assignments. The accession for the treatment RNA sequencing and the repository identifiers for the derived reference data, compound scores and figure data are pending. The available CCK-8 records contain summary estimates and plots.

\section*{Code availability}
A public release of the analysis scripts, fitted classifiers and plotting code is pending confirmation of the distribution terms and repository identifiers.

\section*{Ethics and consent}
We reused public human sequencing data and analysed cell-line assay and treatment records. The authors still need to verify the conditions of the original consent, the institutional determination for this work and any requirements for publication.

\section*{Acknowledgements}
We thank the study participants and investigators who made the source datasets available. Funding sources, award identifiers and funder roles await author confirmation.

\section*{Author contributions}
The author list and affiliations follow the supplied manuscript. The authors have yet to confirm their individual contributions and correspondence details.

\section*{Competing interests}
Individual declarations are pending confirmation by the authors.

\section*{Supplementary information}
The Supplementary Information contains three figures and five tables covering sample membership, reference status, classifier performance, compound eligibility, cell assays and treatment responses.

\nolinenumbers
\begingroup
\linespread{1.08}\selectfont
\renewcommand{\bibfont}{\normalfont\fontsize{10}{12.5}\selectfont}
\setlength{\bibsep}{3.25pt plus .35pt minus .35pt}
\endgroup

\end{document}